\documentclass[iop]{emulateapj} 
\shortauthors{Sekanina}
\shorttitle{Twilight of the Kreutz System?}
\slugcomment{Version \today }

\begin{document}
\title{Do We Witness a Twilight of the Kreutz Sungrazer System?}
\author{Zdenek Sekanina}
\affil{La Canada Flintridge, California 91011, U.S.A.; {\sl ZdenSek@gmail.com}}

\begin{abstract} 
The harvest of Kreutz sungrazers discovered from the ground in
the 21st century has so far~been~disappointing, although only 
a quarter-century is behind us.  The catch consists of one
headless~wonder and two objects that did not make it to perihelion.
One may or may not call them a cluster,~depending on the definition;
each belongs to another population and has a different
history.~I~offer~overwhelming evidence for {\it nontidal\/} fragmentation,
whose most striking outcome appears~to~be~a~growing~deficit~of
naked-eye sungrazers.~Other effects of this process are
increasingly perceived, as~time~has~been~pass\-ing following the
giant sungrazers of the 19th century, and this will continue
until the 26/27th-century return, when losses are to be replenished.
An interesting feature of the~Kreutz~system's ``aging''~is~that
SOHO sungrazers of Population~II are sparse relative to their likes
of Population~I.  I propose that this is so because of---not
in spite of---the high propensity of Population~II for
fragmentation,\,the~brightness~of most such objects being below
the detection threshold of current spaceborne~instrumentation.~In~the
future they may be imaged as a continuous band of luminous
material spread along~the~inbound~orbit.
\end{abstract}
\section{Introduction} 
In his first major paper on the Kreutz system of sungrazing comets,
Marsden (1967) remarked that the times of their appearances were
distributed in a highly nonuniform manner, making up three distinct
clusters in, respectively, the late 17th century, the 19th century,
and in progress at the time he wrote the paper.\footnote{The final
member of this cluster appeared three years after Marsden's paper
had been published.\vspace{-0.06cm}}  After his extensive analysis
of the orbital properties of the Kreutz comets, he concluded that the
clustering ``must be largely fortuitous.''  Even though Marsden did
not stipulate over what period of time the members of a cluster ought
to appear in order to qualify as such, the 19th- and 20th-century
threesomes arrived within an interval of seven years.  The duration
--- in fact the very existence --- of the 17th-century cluster was
somewhat questionable because it was unclear whether C/1689~X1 and
C/1695~U1 were at all Kreutz sungrazers.  Whereas in his 1967 paper
Marsden listed both of them as possible members of the Kreutz
system, Marsden \& Williams' (2008) {\it Catalogue~of Cometary
Orbits\/} shows that they were not.  This left C/1668~E1 and
X/1702~D1 as the only probable Kreutz comets, a pair too far apart to
be classified as a cluster.  However, Hasegawa \& Nakano's (2001)
list of potential Kreutz comets contains, besides C/1668~E1,
three additional objects recorded in China between 1663 and 1673.
Besides, these authors single out C/1695~U1 as a possible Kreutz
sungrazer after all, based on available Korean and Chinese data.
Accordingly, the 17th-century cluster may have consisted of four
objects over a period of 10~years or six objects over a period of
39~years.

In their paper on cascading fragmentation of bright Kreutz
sungrazers, Sekanina \& Chodas (2007) tabulated a total of
eight clusters between 1564 and 1970, established from an
expanded database of potential Kreutz comets.  The maximum
and average numbers of objects per cluster were, respectively,
nine and close to four, and the duration varied between four and
thirty years, averaging 17.6~years.  Based on these results was
a prediction that another cluster of bright Kreutz comets was
on its way to the Sun in the coming decades of the 21st century,
with the earliest objects expected to arrive perhaps as soon
as the 2010s.  By {\it bright\/} one understood {\it visible
(preferably with the naked eye) from the ground\/}, not only
with instruments on board the Sun-monitoring spacecraft,
such as the {\it Solar and Heliospheric Observatory\/}~(SOHO),
in close proximity of the Sun.~Optimism was expressed that
mankind could again experience a celestial spectacle similar
to those offered in the past.

\section{The Reality} 
When comet C/2011\,W3 was discovered\,(Lovejoy~2011)
four years after the prediction of the Kreutz system's
21st-century activity had been published, there was every
reason to believe that this object was the first member of
a new cluster.  The comet appeared to survive perihelion
seemingly intact, but when its nucleus abruptly disintegrated
less than two days later (Sekanina \& Chodas 2012), it
became clear that we had to do with another {\it headless
wonder\/}, akin to the Great Southern Comet of 1887
(C/1887~B1), a member of the 19th century cluster.

Thirteen years later, a second Kreutz sungrazer~of~the 21st
century, C/2024~S1, was detected from the ground, this time
by R.~Siverd of the {\it Asteroid Terrestrial-Impact Last
Alert System\/} (ATLAS) project on Mt.\ Haleakala, Maui,
Hawaii (Denneau 2024).  The comet's light curve consisted
essentially of a few outbursts, and discovery may have been
facilitated thanks to one of them.  The apparent brightness
peaked about 13~hours before peri\-helion and a second time
some 5$\frac{1}{2}$~hours later,\vspace{-0.05cm} when the
magnitude equaled 2.5 (Paradowski 2024).  The comet then
began to fade rapidly, its final traces in the Stereo-A's
C{\scriptsize OR}-2 coronagraph disappearing only 2.3~hours
before perihelion, at a heliocentric distance of 4.1~solar
radii (Jewitt et al.\ 2025).\vspace{0.04cm}\pagebreak

It took only a little over one year to make a ground discovery
of a third Kreutz sungrazer, C/2026~A1.  It was found at a
record preperihelion heliocentric distance of more than 2~AU,
a feat achieved by Maury (2026)~as part of the MAPS project's
survey undertaken at San Pedro de Atacama, Chile.  On the one
hand, the comet~was~a~hit on account of its exceptionally
long orbital period of more than 1600~years, which is unique
among~sungrazers~with known orbital periods.  It appeared that
the sungrazer was an outlying fragment of one of the daylight
comets, seen by Ammianus Marcellinus in AD~363, and~the~only
second-generation fragment of Aristotle's comet that
has been observed beyond the 12th century (Sekanina 2026a,
Sekanina \& Kr\'olikowska 2026).  On the other hand, the comet
was a disappointment from the standpoint of its performance;
it was yet another bright dwarf sungrazer, its terminal
explosion taking place merely 2~hours before perihelion
(Sekanina 2026b).  Some parts of its tail were observed to
survive perihelion thanks to the concave hyperbolic orbits
of submicron-sized grains of silicate composition, whose
perihelion distances were large enough to avoid harsh
sublimation effects.

\begin{table}[b] 
\vspace{0.75cm}
\hspace{-0.2cm}
\centerline{
\scalebox{1}{
\includegraphics{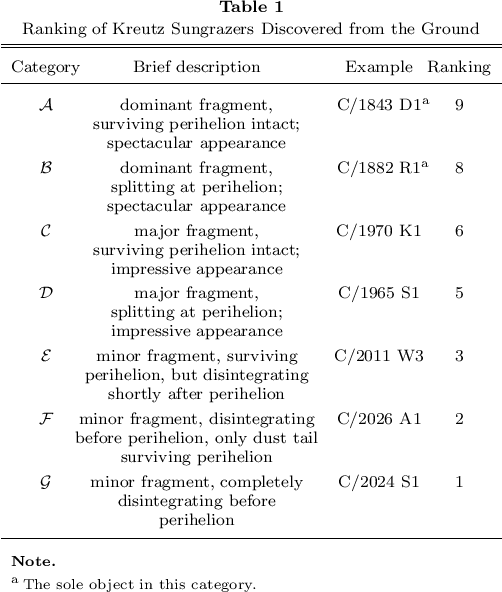}}}
\vspace{-0.08cm}
\end{table}

\section{Comparisons of the Kreutz Sungrazers in\\the 19th,
20th, and 21st Centuries} 
Even though we have only a little over a quarter of the 21st
century behind us, it is insightful to compare details of the
ground-based data on the Kreutz sungrazers in the 19th, 20th,
and 21st centuries.  One has to keep in mind that the 21st
century is disadvantaged, because we do not know what the
remaining 74~years are going to reveal in terms of Kreutz
sungrazers' arrivals.

In order to meaningfully compare the degree of prominence of
sungrazers in the three centuries, I first adopt a ranking
system briefly described in Table~1; it provides a reference
not only to the appearance of each category of objects, but
also to their place in the architecture of the Kreutz system.

To discover three Kreutz sungrazers from the ground took
26~years from the beginning of the 21st century, but
65~years in the 20th century\,(C/1945\,X1,\,C/1963\,R1,\,and
C/1965\,S1), and 82~years in the 19th century\,(C/1843\,D1,
C/1880\,C1, and X/1882\,K1).~These\,numbers\,are\,of\,course a
measure of increasing prowess of observers for discovering
comets rather than anything else.

More intriguing is to compare the total ranking after first
three Kreutz comets in each century.  Given that according
to Table~1 C/2011~W3 was category $\cal E$, C/2024~S1 was
category $\cal G$, and C/2026~A1 was category $\cal F$,
the total ranking for the 21st century is {\small \bf 6}.
Next, since~C/1945~X1 was most probably category $\cal G$
(it could even have been category $\cal F$), C/1963~R1 was
category $\cal C$, and C/1965~S1 was category $\cal D$, the
relevant ranking for the 20th century comes out to be {\small
\bf 12} (possibly {\small \bf 13}).  Finally, because C/1843~D1
was category $\cal A$, C/1880~C1 was category $\cal C$, and
X/1882~K1 was almost certainly category $\cal G$, the relevant
ranking for the 19th century is {\small \bf 16}.

Here one could see a clear downturn in the averaged prominence
of the Kreutz sungrazers over the three centuries.  If next
comes a brilliant one, it could at most be of category $\cal C$,
and the total ranking of the 21st century after four Kreutz
comets would be {\small \bf 12}.  One finds out that the ranking
after four sungrazers would be {\small \bf 18} (or {\small \bf
19}) for the 20th century and {\small \bf 24} for the 19th century,
so that the downturn in the ranking of the 21st century would
not be reversed, even if a very bright object should appear
in the near future, which is interesting.

Do we then witness a twilight --- or even {\it the\/} twilight ---
of the Kreutz system?  An answer to this question depends on
characteristic features of cascading fragmentation and the
relationships among fragments of different generations, as
discussed in the following.

\section{No Ultimate Twilight of the Kreutz System} 
A significant long-term parameter of the Kreutz system is the
characteristic orbital period, about 750~years, an {\it average\/}
time over which the {\it most massive\/} fragments of a $k$-th
generation turn into those of a $(k + 1)$-st generation because
of tidal breakup at perihelion.  However, given that fragments
have a broad range of orbital periods, the temporal distribution
of all {\it less massive\/} ones gets entirely mixed up after very
few revolutions about the Sun, sometimes after a single revolution.

The number of fragments would grow with time exponentially,
if a significant fraction of daughter-generation fragments
did not disintegrate by next perihelion.  The maximum
number of perihelion passages that a fragment could survive
remains unknown, but the two Kreutz sungrazers that are believed
to have been most massive --- C/1843~D1 and C/1882~R1 ---
apparently were the third-generation fragments of the
progenitor (the nucleus of Aristotle's comet) and there is
no clear sign that would indicate that either of them should
fail to survive yet another return to perihelion in
approximately six centuries from now.  In the case of
C/1882~R1 it should be its fragment~B, whose orbital
period was essentially identical to the orbital period
of the comet before it split.  On the other hand, because
of its erratic brightness behavior, it is nearly certain
that fragment~A will not live beyond its next perihelion
some five centuries from now, while the fates of fragments
C and D, predicted to reach perihelion, respectively,
some seven and eight centuries from now, are uncertain.

This line of argument rules out the possibility that we are
witnessing the {\it ultimate\/} twilight of the Kreutz
system.  Six centuries from now our distant descendants
ought to be watching its great spectacles, even if they might
not necessarily rival fully those offered by the two 19th
century sungrazers.  Similarly, the shows presented by
C/1843~D1 and C/1882~R1 may have been slightly less
impressive than that orchestrated by X/1106~C1 seven
centuries earlier, etc.

\begin{table}[t] 
\vspace{0.13cm}
\hspace{-0.2cm}
\centerline{
\scalebox{1.008}{
\includegraphics{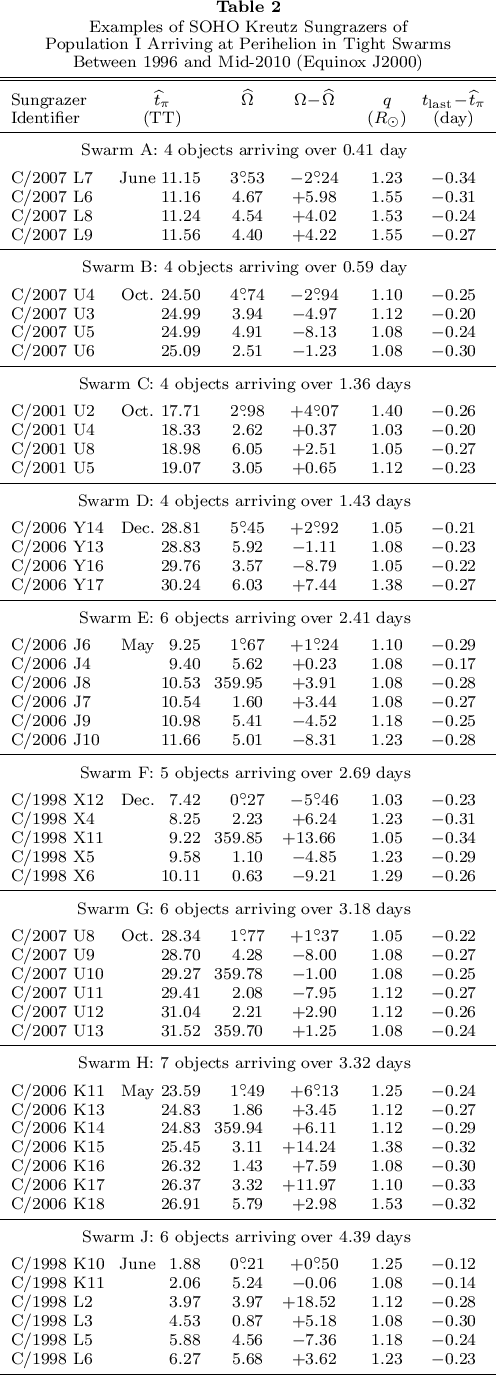}}}
\vspace{0cm}
\end{table}
\section{Episodic Distribution of Dwarf Sungrazers}
This long-term recurrence of celestial shows is realistic for massive
fragments.  Nontidal fragmentation, which proceeds along the {\it
entire orbit\/}, significantly accelerates the process of attrition
and progressive decay of minor, much less massive fragments.
Overwhelming evidence for this process among dwarf sungrazers (such
as those seen in images taken with the coronagraphs on board SOHO; see
Sekanina 2000)\vspace{-0.03cm} is provided by their episodic distribution.
The individual members of each {\it swarm\/}\footnote{Use of the term
{\it swarm\/} is intended to distinguish these groups of dwarf sungrazers
from the clusters of the bright comets of the Kreutz system in
Section~1.\vspace{0cm}} differ from one another usually by less than
1~day~in~the perihelion time, but by as much as degrees in the angular
elements and by a sizable fraction of the solar radius in the perihelion
distance, ruling out tidal fragmentation.  Remarkable examples
of swarms of dwarf sungrazers are listed in Table~2, slightly edited
version of a table from Sekanina (2024a),\vspace{-0.06cm} in which
columns~2 through~6~offer, respectively, the true perihelion time,
$\widehat{t}_\pi$;\vspace{-0.06cm} the true longitude of the ascending
node, $\widehat{\Omega}$; the difference\vspace{-0.07cm} between the
nominal and true values of the node, $\Omega \!-\!\widehat{\Omega}$;
the nominal perihelion distance, $q$, in units of solar radius,
$R_\odot$; and the difference between the time of the last observation
and perihelion time, $t_{\rm last} \!-\!\widehat{t}_\pi$, in days.
The {\it nominal\/} elements are\vspace{-0.055cm} from Marsden's
computations of parabolic gravitational orbits,\footnote{For all
entries before 2008~May~15, see Marsden \& Williams (2008); for
later entries and all values of $t_{\rm last}$, see selected issues
of the {\it Minor Planet Circular\/}.\vspace{0.07cm}} the {\it
true\/} values of $\widehat{\Omega}$ and $\widehat{t}_\pi$ have
been corrected for strong nongravitational effects, using a
dependence of the nominal ecliptic latitude of perihelion on
the nominal nodal longitude (Sekanina 2022) and a correction
formula (Sekanina 2024a), respectively.  Note that \mbox{$t_{\rm
last} \!<\! t_\pi$} for every entry, as all these comets perish
before perihelion.  The least negative value, $-$0.12~day, refers
to an important bright sungrazer C/1998~K10 mentioned below.

All tabulated dwarf comets are members of Population~I, as is in fact
a vast majority of the SOHO sungrazers.  The number of members of
Population~II and other populations is one order of magnitude smaller.
The history of SOHO's Population~I objects is easy~to~guess, as all of
them ought to be fragments of comet X/1106~C1.  The orbital periods
of the dwarf sungrazers\vspace{-0.015cm} in Table~2 range from
892$\frac{1}{3}$~years for Swarm~J to 901$\frac{3}{4}$~years for
Swarm~G, averaging 897~years or 160 years longer than the orbital
period of the parent comet.

This difference in the orbital periods is important, because it may
indicate one of three scenarios regarding the fragments' origin and/or
evolution, or possibly a combination of all three.  Given that the
perihelion distance of X/1106~C1 is predicted to have equaled 0.005342~AU
(Sekanina \& Kracht 2022), its true post-perihelion orbital period of
737~years suggests that the tabulated dwarf sungrazers derived from a
common fragment that was located at least 3.2~km from the center of mass
of the parent nucleus along the prolonged radius vector, if it separated
precisely at perihelion (Table~3).  Otherwise the fragment would have been
located farther from the center of mass.  That is the first possibility.
The second possibility is that the fragment was released from~the parent
nucleus with a certain separation velocity.  If~it was released precisely
at perihelion in the direction~of the orbital motion of the parent comet,
the velocity~was 1.2~m/s.  The third possibility is that the gap of
160~years~is~a~\mbox{result} of an outgassing-driven nongravitational
acceleration,~which over the entire orbit averaged about 0.325 the Sun's
gravitational acceleration.  However, this is unlikely, because this
nongravitational acceleration is comparable to those, which the dwarf
sungrazers were found to have been subjected to at the very end of
their lifetimes, shortly before they sublimated away (Sekanina \&
Kracht 2015).

\section{Fragmentation in Populations I and II:\\An Apparent Contradiction}
%
The well-known, enormous prevalence of Population~I dwarf sungrazers in
the SOHO database (e.g., Figures~1 and 2 of Sekanina 2022) suggests that
the Great Comet of 1106 must have fragmented near the Sun.  Yet, when its
most massive part returned as the Great March Comet of 1843 (C/1843~D1),
it was {\it not\/} observed to split, only to fade rapidly over a period
of seven weeks after perihelion.  Ironically, the steep drop in
brightness may have been a corollary of the comet's resistance to
fragmentation, as the cross-sectional area of the nucleus did not
enlarge after perihelion --- it actually diminished because of
intense surface sublimation very close to the Sun.

Whether the 1106 comet split into {\it major fragments at perihelion\/}
is unknown, although comet C/1668~E1 could be one such fragment (e.g.,
Kreutz 1901, Sekanina 2026c).  If so, there is a good chance that another
major fragment will show up around 2050.  On the other hand, the Great
Southern Comet of 1880 (C/1880~C1) and the Great Southern Comet of 1887
(C/1887 B1) appear~to~be products of nontidal fragmentation of X/1106~C1.

The behavior of the 1106 sungrazer differed substantially from that of
the Chinese comet of 1138, the parent to two important sungrazers of
Population~II, the Great September Comet of 1882 (C/1882~R1) and comet
Ikeya-Seki (C/1965~S1).  Their existence is the proof that the 1138
comet had definitely split at perihelion.  Furthermore, both the 1882
and 1965 comets were observed to likewise split at their perihelia, the
first into six separate nuclei, the second into two.  Yet, the dwarf
sungrazers of Population~II are fairly scarce!  Why the contradiction?

Likewise of interest from this standpoint is comparison of two {\it
bright\/} dwarf sungrazers:\footnote{Bright dwarf sungrazers are here
understood to be dwarf sungrazers (failing to survive perihelion)
that reach a peak magnitude of 3 or brighter shortly before
disintegration.\vspace{-0.1cm}}
C/1998~K10, the leading piece of a close pair (with C/1998~K11) of
Population~I, and C/2024~S1 of Population~II.  They had one trait in
common --- they both perished at about the same time before perihelion:\
C/1998~K10 2.9~hours before perihelion at 4.8~solar radii from the Sun,
C/2024~S1 2.3~hours before perihelion at 4.1~solar radii (Jewitt et al.\
2025), as already noted.  The {\it major\/} difference between them
was that C/1998~K10 was detected only after it entered the field of
view of the SOHO's C3 coronagraph, less than 40~hours before perihelion
at 32~solar radii (or 0.148~AU) from the Sun, while C/2024~S1 was
discovered from the ground 31~days before perihelion at a heliocentric
distance of more than 1~AU and a geocentric distance of about 1.4~AU
as an object of magnitude 15!  Since C/1998~K10 peaked at magnitude 0.7
(Knight et al.\ 2010), while C/2024~S1 at magnitude 2.5, the rate
of brightening of C/1998~K10 must have been much steeper.  Also,
C/1998~K10 appeared as a single object till the very end, whereas
C/2024~S1 was already fragmenting in early October 2024, some
three weeks before perihelion, as seen in the images taken by Jewitt
et al.\ (2025) with the 256-cm Nordic Optical Telescope (NOT) at
Roque de los Muchachos Observatory, La Palma, Canary Islands.

It appears that C/2024~S1 is the only {\it bright\/}~dwarf~sun\-grazer
of Population~II as yet identified, with the possible exception of
C/1945~X1 (Section~7.4).  I found~no~sun\-grazer of this category among
750~SOHO dwarf comets discovered between 1996 and 2010 (Sekanina
2024b),~for which Marsden computed nominal parabolic orbits~exclu\-sively
from the database of C2 coronagraphic images.

The very unusual sungrazer C/2024 S1 substantially strengthens
the presented finding that the Population~II dwarf sungrazers
are rare relative to those of Population~I.  In the following I
put forward arguments, which suggest that this must be so not
{\small \bf in spite of} the propensity of Population~II objects
for cascading fragmentation, but {\small \bf because of} it.

\begin{table*}[t] 
\vspace{0.12cm}
\hspace{-0.2cm}
\centerline{
\scalebox{1}{
\includegraphics{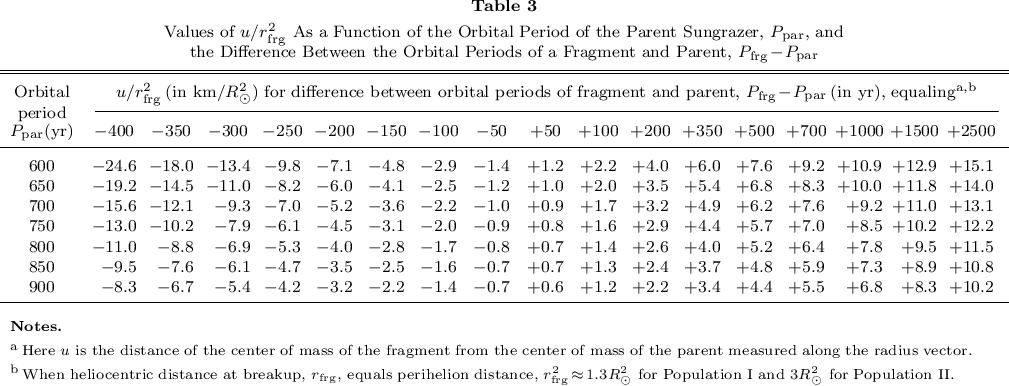}}}
\vspace{0.6cm}
\end{table*}
%

\section{Deficit of Population II Sungrazers} 
In Section 5 I mentioned that the swarms of SOHO dwarf sungrazers
of Population~I lagged the parent comet by about 160~years and
that it is possible that this time delay is a measure of the
position of the parent fragment of the swarms and perhaps of
the entire assemblage of SOHO's dwarf sungrazers of Population~I.
This hypothesis is based on the high sensitivity of the orbital
period of a detaching piece on its distance $u$ in the radial
direction from the comet's center of mass at close proximity to
perihelion.  The difference between the orbital periods of the
fragment and the parent allows one to determine the ratio of $u$
to the square of the heliocentric distance at fragmentation,
$r_{\rm frg}$.  Table~3 presents\vspace{-0.055cm} the values
of~$u/r_{\rm frg}^2$ as a function of the orbital period of the
parent comet, $P_{\rm par}$, and the difference between the
orbital periods of the fragment and parent, \mbox{$P_{\rm frg}
\!-\! P_{\rm par}$}.  If\vspace{-0.015cm} the fragment
separates exactly at perihelion, the distance $u$ in km is
given when one multiplies the tabulated value by a factor of a
little less than 1.5 for Population~I or approximately 3 for
Population~II.

The table displays interesting features.  Fragments with an
orbital period of $\sim$2400~years, derived directly from
Aristotle's comet at perihelion and classified as a Super-Kreutz
sungrazers (Sekanina 2023), would be~at~an antisolar location
some 20~km from the center of mass.  On the other hand, the
upper left corner of Table~3 would belong to fragments with orbital
periods as short as 200~years.  They would have to be located
40 to 70~km sunward of the center of mass, an unrealistic
position except in a huge parent.

\subsection{A Selection Effect} 
In Section 5 I noted that the fragment(s) responsible for the
swarms in Table~2 should have been characterized by \mbox{$u
\simeq 3.2$ km}.  From Table~3 it follows that the same
value of $u$ would describe the 1882 sungrazer's debris of
the 1138 parent if its orbital period were \mbox{$P_{\rm
frg} = 809$ years}, in which case it would have arrived at
perihelion in the late 1940s.  Similarly, the Ikeya-Seki's
debris of the 1138 parent would have \mbox{$P_{\rm frg} =
905$ years} and should arrive in the early 2040s.  In
either case the SOHO database would miss it completely.

Of course, the Population II dwarf comets do not have to
have the same value of $u$ as the swarms of Population~I.
The point here is that unless the Population~II dwarf
comets were heavily concentrated near the values of $u$
ranging between 5.4 and 5.9~km, they could not be found
in the years 1997--2010, for which we have Marsden's
nominal orbits.  This is the matter of a selection effect.

\subsection{Swarms and Propensity for Fragmentation} 
While the selection effect cannot be ruled out, it does
not present a truly compelling argument.  The fact that the
propensity of Population~II sungrazers to fragmentation
exceeds substantially that of Population~I sungrazers has
implications that need to be examined in detail.

The swarms of the SOHO Kreutz comets of Population~I look
so prominent because they are very tight.~Cursory inspection
of Table~2 shows that the gaps between the perihelion times
of the neighboring members in the nine swarms extend over up
to 1.9~days, while the average gaps range from 0.14~day for
Swarm~A to 0.88~day for Swarm~J.  Some of the swarms could
be organized another way and one would get averages that
slightly differ from the current ones, yet convey the same
message:\ it would be absurd to attribute the tiny
differences in the perihelion time to effects of the
Sun's tidal forces at the beginning of the journey of these
sungrazers' parent fragments.  The swarms present one of the
most powerful pieces of evidence for cascading fragmentation
of {\it nontidal nature\/} throughout the orbit, a process
that is integral part of the evolution of the Kreutz system.

To learn what is disclosed by the episodic distribution of
perihelion times of individual members of the swarms, it
is enlightening to compare the data in Table~2 with those
in Table~4, in which hypothetical fragments are assumed
to have separated nontidally at various locations
along the orbit of their parent sungrazer.  Each such
location is defined by the heliocentric distance either
before, at, or after aphelion, in simulated orbits of the
Great Comet of 1106, the presumed parent of Population~I
(relevant to the swarms in Table~2), on the left, and the
Chinese comet of 1138, the presumed parent of Population~II,
on the right.  The hypothetical fragments are assumed
to have separated from one another with a velocity of
1~m/s along the radius vector, one in the direction away
from the Sun (positive velocity), the other toward the
Sun (negative).  Their relative velocity is therefore
2~m/s, and the scenario can be visualized as a breakup
of a mass into two equal parts.  The numbers of interest
are the times at which the two fragments arrive at their
next perihelion relative to the time that the mass would
arrive at if it did not split.

Any fragment that separated in the direction away from the Sun
arrives at next perihelion later (\mbox{$\Delta t_\pi^+ > 0$)} and
any fragment that separated toward the Sun, earlier (\mbox{$\Delta
t_\pi^- < 0$)}, as expected.  There is nearly perfect symmetry.
The velocity components in the transverse and normal directions
are ignored, because their contributions to the perihelion time
are generally minor or negligible (except near the previous
perihelion, when tidal fragmentation is involved, a scenario
not considered here).  It is interesting that the differences
between the orbits of the two populations barely show up in
the tabulated data.

\begin{table}[t] 
\vspace{0.16cm}
\hspace{-0.2cm}
\centerline{
\scalebox{0.99}{
\includegraphics{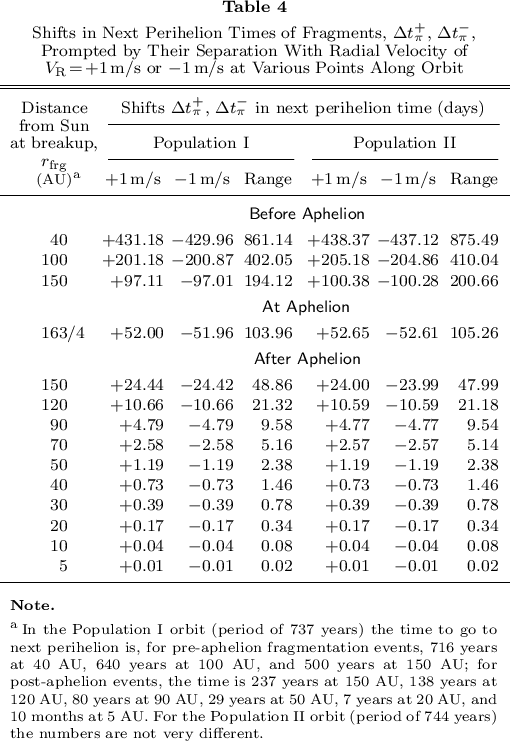}}}
\vspace{0.6cm}
\end{table}

The perihelion time of a fragment is seen in Table 4 to
depend critically on the point in the parent's orbit where
the nontidal fragmentation event took place.  The variations
in the magnitude of the effect and the rate of change from
point to point are fascinating.  At 150~AU from the Sun
before aphelion a given radial velocity moves the
perihelion time four times as much as at 150~AU after
aphelion.  At 100~AU the perihelion-time shift ratio
increases to about 30 and at 40~AU to 600!

Returning now to the swarms of SOHO sungrazers in Table 2, the
perihelion times of neighboring members differing by up to 1.9~days
suggest that, given the assumed separation velocity, the fragments
detached after aphelion at heliocentric distances of less than
some~45~AU~or less than $\sim$25~years {\it before (the parent's)
perihelion\/}.  Also, there are interesting relationships
among the different swarms.  For example, the average perihelion
times of Swarms~B and G are only 5~days apart, so that their
parent fragments --- let us call them K and L, respectively
--- may have separated from each other at approximately 70~AU
from the Sun, some 51~years before perihelion.  Similarly,
Swarms~E and H have perihelion times 15~days apart, so their
parents may have separated at about 133~AU from the Sun or
174~years before perihelion.  Next, let M be the parent of K
and L.  If it did not split, it would have passed perihelion on
2007 Oct~27, 138~days after the parent of Swarm~A.  Interpolating
Table~4, one could see that Sungrazer~M and the parent of Swarm~A
may have been a single mass until about 162~AU {\it before
aphelion\/}, or some 430~years before perihelion.  In this
context one should point out that Swarms~F and J are still
further apart, fully 187~days, which suggests that their
parents may have broken off from a single mass at approximately
152~AU before aphelion, or crudely 490~years before perihelion.
And if all swarms in Table~2 should have derived from a single
protoparent, the gap in the perihelion times would extend
over close to 9~years (from 1998 to 2007), suggesting
that~an~early fragmentation event may have taken place
between 3 and 4~AU, only six months following the previous
perihelion.

All these numbers are of course dependent on the choice of
the radial separation velocity and are therefore very uncertain.
Yet, they show a distinct pattern involving fragments of
consecutive generations, whose cascading fragmentation
appears to have begun long before aphelion and continued
well beyond it until complete disintegration.  Indeed,
the members of the pair C/2007~U3 and C/2007~U5 of Swarm~B
as well as the pair C/2006~K13 and C/2006~K14 of Swarm~H
are seen to have arrived at perihelion less than 0.01~day
apart, implying fragmentation events between 3 and 4~AU,
just around six months before perihelion.

The rationale for this extensive investigation of the
episodic distribution of SOHO sungrazers is of course
prompted by my inquiry of whether this process could
somehow contribute to the deficit of Population~II
sungrazers in the SOHO database because of their
relentless fragmentation.  More specifically, I am
looking for an answer to a question:\ Could the
substantially lower perihelion-arrival rate of the
dwarf comets of Population~II be related to the
way in which cascading fragmentation distributes 
them along the orbit?  Is it possible that the dwarf
sungrazers of Population~II stretch over a much wider
orbital arc than those of Population~I, thereby
bringing down the spatial density in an inbound
stream of fragments in comparison?

This issue cannot be addressed rigorously, but approximate
scenarios can readily be formulated~and~\mbox{examined} using
a variety of gimmicks.  In the following,  I use the data
from Table~4 to model a nontidally, repeatedly splitting
sungrazer, arranged as a linear chain of fragments, of
progressively increasing length along the radius vector
and leading to a gradually widening range of the fragments'
perihelion times.  A population of objects highly susceptible
to fragmentation should begin to fragment earlier and to do so
more often than a population of less susceptible objects.
Resulting line densities of fragments, or the rates of their
arrival to perihelion, are computed and tested for trends
in their parametric dependence.

To begin with, I assume a highly simplified fragmentation scenario:\
at a given location in the orbit, at time $t_0$, a sungrazer splits
into two equal first-generation fragments, which end up in orbits
with the perihelion times that differ from that of the sungrazer
by, respectively, $\Delta t_\pi^+$ and $\Delta t_\pi^-$, so that
their range is \mbox{$\Delta {\cal R}_0 = \Delta t_\pi^+ \!-\!
\Delta t_\pi^-$}.  At time \mbox{$t_1 = t_0 \!+\! \Delta t$} each
half of the sungrazer splits into two equal second-generation
fragments, the perihelion-time range of the foursome widening by
${\Delta \cal R}_1$.  Each~of the four fragments splits into two
equal third-generation fragments at time \mbox{$t_2 = t_1 \!+\!
\Delta t = t_0 \!+\! 2 \Delta t$}, the perihelion-time range of
the group widening by $\Delta{\cal R}_2$, etc.  Over a time period
of $t_\nu \!-\! t_0$, moments {\it before\/} the beginning of a
$(\nu\!+\!1)$-st fragmentation cycle, the overall perihelion-time
range of the chain of fragments, a function of parameters $t_0$
and $\Delta t$, amounts to
\begin{equation}
{\cal R}_\nu = \Delta{\cal R}_0 \!+\! \Delta{\cal R}_1 \!+\!
 \Delta{\cal R}_2 \!+\! \ldots \!+\! \Delta{\cal R}_{\nu-1},
\end{equation}
implying in retrospect that the perihelion-time~range~fol\-lowing the
initial splitting equaled \mbox{${\cal R}_1 \!=\! \Delta {\cal
R}_0$},\,etc.~A~total number of fragments of a $\nu$-th generation that
make up the chain at times from $t_{\nu-1}$ to $t_\nu$ is equal
to \mbox{${\cal N}_\nu = 2^\nu$}.

In practice, it is convenient to choose time $t_0$ and the number
of time intervals (= the number of fragment generations), $\nu$, as
parameters and compute $\Delta t$ from
\begin{equation}
\Delta t = \frac{t_\pi \!-\! t_0}{\nu},
\end{equation}
where $t_\pi$ is a selected perihelion time in the 2000s.  To simplify
the computations, I first normalize time to a unit dimensionless
interval by writing \mbox{$\tau = t/P$}, \mbox{$\tau_0 = t_0/P$},
\mbox{$0 \!\leq\! \tau \!\leq\! 1$}, where $P$ is the orbital period
of the parent comet.  The step $\Delta t$ becomes $\Delta \tau$ and
Equation~(2) is now replaced by \mbox{$\Delta \tau = (1 \!-\! \tau_0)/\nu$}.

In addition, the curve of perihelion-time range, $\Delta {\cal R}$, needs
to be approximated by some function.  Although the differences between
Populations~I and II are trivial, I use the numbers for Population~II
from Table~4.  I find that for \mbox{$0.02 \!\leq\! \tau \!\leq\! 0.90$}
the dependence of $\Delta {\cal R}$ on $\tau$ can satisfactorily be
fitted by an exponential:
\begin{equation}
\Delta {\cal R}(\tau) = A \exp[-B \tau],
\end{equation}
where \mbox{$A = 900$ days} and \mbox{$B = 4.6$}.  In addition, while
on a log scale the approximation appears poor in the interval of
\mbox{$0.9 \!<\! \tau \!\leq\! 1$}, the value of $\Delta {\cal R}$
never exceeds several days.  Equation~(3) thereby offers a satisfactory
fit in an entire interval of \mbox{$0.02 \!\leq\! \tau \!\leq\! 1$}.

In the initial fragmentation event, the sungrazer splits at normalized time
$\tau_0$ into two halves and \mbox{${\cal R}_1 = \Delta {\cal R}(\tau_0)$}
following Equation~(1).~In the second step, at normalized time
$\tau_1$, the splitting of the leading fragment widens the range of
perihelion times by \mbox{$\frac{1}{2} \Delta {\cal R}(\tau_1)$} in
one direction, the splitting of the trailing fragment by the
same amount (under conditions of strict symmetry) in the opposite
direction.  Together, the leading and trailing fragments widen the
perihelion-time range of the split sungrazer by $\Delta {\cal R}(\tau_1)$
to a total of \mbox{${\cal R}_2 = \Delta {\cal R}(\tau_0)\!+\!\Delta
{\cal R}(\tau_1)$}.  As the function in Equation~(3) declines with time,
in the third step, at normalized time $\tau_2$, the sungrazer's
perihelion-time range is further widened by the new leading and
trailing fragments to \mbox{${\cal R}_3 = \Delta {\cal R}(\tau_0)
\!+\! \Delta {\cal R}(\tau_1) \!+\! \Delta {\cal R}(\tau_2)$}.  Given
that consecutive fragmentation cycles are separated in this scenario by
a step of $\Delta \tau$, it is generally
\begin{eqnarray}
{\cal R}_\nu & = & \Delta {\cal R}(\tau_0) + \Delta {\cal R}(\tau_0 \!+\!
 \Delta \tau) + \Delta {\cal R}(\tau_0 \!+\! 2 \Delta \tau) \nonumber \\
 & & + \Delta {\cal R}(\tau_0 \!+\! 3 \Delta \tau) + \ldots
 + \Delta {\cal R}(\tau_0 \!+\! \{\nu \!-\! 1\} \Delta \tau) \nonumber \\[0.2cm]
 & = & \Delta {\cal R}(\tau_0) \left( 1 + \exp[-B \Delta \tau]
 + \exp[-2B \Delta \tau] \right. \nonumber \\
 &   & \left. + \exp[-3B \Delta \tau] + \ldots + \exp[-\{\nu\!-\!1\} B
 \Delta \tau] \right) \nonumber \\
 & = & A \exp[-B \tau_0] \sum_{k=0}^{\nu-1} \exp[-kB\Delta \tau].
\end{eqnarray}
The ratio of ${\cal N}_\nu/{\cal R}_\nu$ measures the rate of arrival of
fragments at perihelion or their line density along the terminal part
of the inbound orbit under the given conditions,
\begin{equation}
\frac{{\cal N}_\nu}{{\cal R}_\nu} = \frac{2^\nu}{A} \exp[B \tau_0]
 \!\left(\,\sum_{k=0}^{\nu-1} \exp[-kB \Delta \tau] \! \right)^{\!\!\!-1}\!\!.
\end{equation}
%

%
\begin{table}[ht] 
\vspace{0.14cm}
\hspace{-0.2cm}
\centerline{
\scalebox{1}{
\includegraphics{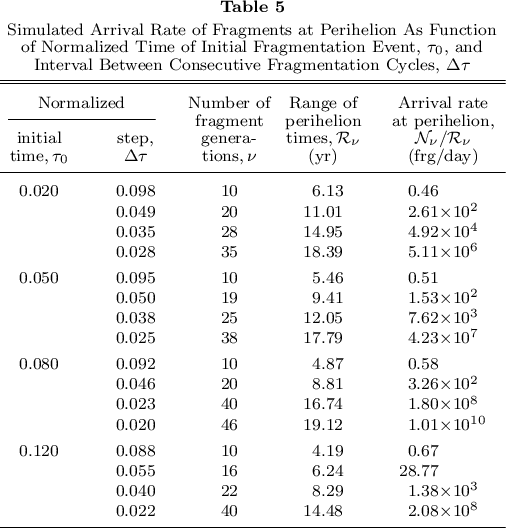}}}
\vspace{0.65cm}
\end{table}

Expressions (4) and (5) are enumerated in Table~5 for starting
fragmentation times, $\tau_0$, corresponding to pre-aphelion
heliocentric distances of, crudely, 32~AU, 58~AU, 76~AU, and
96~AU.~Below 32~AU formula~(3)~is~too~in\-accurate.  Intervals
$\Delta \tau$ between fragmentation cycles~are taken to range
between $\sim$0.02 and $\sim$0.10 the orbital period, so that the
terminal fragment generation, $\nu$, varies from 10 to nearly 50.
The tabulated values of ${\cal R}_\nu$ and ${\cal N}_\nu/{\cal
R}_\nu$ are, respectively, lower and upper limits of their
realistic values, given the way ${\cal R}_\nu$~has~been~defined.

The table shows that the range of perihelion times depends only
weakly on $\tau_0$ and a little more strongly on $\Delta \tau$
(both inversely), but the arrival rate increases exponentially
with the fragments' terminal generation.  The observed arrival
rate of SOHO Kreutz sungrazers (e.g.,~Bat\-tams \& Knight 2017) is
comparable to a case of 10~fragment generations in this scenario.
As the observed rate is accounted for by a number of fragmenting
objects because of the diversity of Kreutz populations, the SOHO
data suggest \mbox{$\nu \!<\! 10$}.~Arrival rates that are orders
of~magnitude higher imply fragments of much higher generations
and considerably smaller dimensions.  An increase by
30~generations implies a drop by a factor of~10$^3$~in~the
size.~A new, promising avenue is thereby opened~in~search for the
culprit responsible for the abysmal deficit~of~the Population~II
sungrazers in the SOHO database.

%
\subsection{Fragments Below Detection Threshold of\\the SOHO Coronagraphs}
%
Accordingly, the premise to be examined advocates that dwarf
sungrazers of Population~II are much more abundant than they appear
to be (and might even be more abundant than those of Population~I),
but because of the high propensity to fragmentation, they are
small and faint, in fact faint enough that the brightness of most
of them is below the detection limit of the SOHO coronagraphs, the
sole reason --- according to this premise --- for their substantial
apparent deficit in comparison to Population~I sungrazers.

Although perhaps a little unexpected at first sight, this proposition
makes perfect sense.  It is also supported by an argument not pointed
out as yet.  The ${\cal R}_\nu$ values are based on an assumed radial
velocity of 1~m/s.  But as the size drops by progressing fragmentation,
so should velocity $V_{\rm R}$ as well as \mbox{${\cal R}_\nu \!\sim\!
V_{\rm R}$}; the arrival rate of fragments should further increase,
while they get still fainter.
%
%

%
\begin{table}[b] 
\vspace{0.5cm}
\hspace{-0.2cm}
\centerline{
\scalebox{1}{
\includegraphics{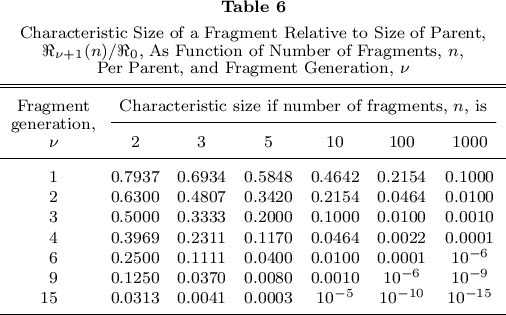}}}
\vspace{0.05cm}
\end{table}

Let us consider a single body of mass ${\cal M}_0$ and characteristic
size $\Re_0$, splitting into $n_0$ first-generation fragments of a given
mass and size distribution.  An average fragment has\vspace{-0.1cm} a
characteristic mass \mbox{${\cal M}_1(n_0) = {\cal M}_0/n_0$} and
size \mbox{$\Re_1(n_0) = \Re_0 n_0^{-\frac{1}{3}}$}.  Next, let us
substitute this population with an equivalent population of fragments
that all have the characteristic size, and consider next that each of them
splits into $n_1$ second-generation fragments, with a variety of mass and
size distributions.  We again make the substitution with equivalent
populations of fragments that all\vspace{-0.09cm} have the characteristic
size \mbox{$\Re_2(n_0,n_1) = \Re_1(n_0) \, n_1^{-\frac{1}{3}}$}, etc.
The characteristic size of fragments of a $(\nu \!+\! 1)$-st generation
is then
\begin{eqnarray}
\Re_{\nu+1}(n_0,n_1,\ldots,n_\nu) & = & \Re_\nu(n_0,n_1,\ldots,n_{\nu-1}) \,
 n_\nu^{-\frac{1}{3}} \nonumber \\
 & = & \Re_0 \prod_{k=0}^\nu n_k^{-\frac{1}{3}}.
\end{eqnarray}
When \mbox{$n_0 = n_1 = n_2 = \ldots = n_{\nu-1} = n_\nu = n$}, one finds
\begin{equation}
\Re_{\nu+1}(n) = \Re_0 \, n^{-\frac{1}{3} \nu}.
\end{equation}

The results are presented in Table 6 for wide ranges of parameters
$\nu$ and especially $n$.  It is apparent that the characteristic size
drops rapidly after just a few generations and for a high number of
fragments per parent almost immediately.  If the brightness varies as
a square of the characteristic size, a drop of 5~magnitudes occurs for
\mbox{$\nu = 2$} and \mbox{$n = 32$}, or for \mbox{$\nu = 10$} and
\mbox{$n = 2$}.

The rationale that explains the apparent deficit of sungrazers of
Population~II by their brightness being below the detection threshold
of the SOHO's coronagraphs appears to be generally supported by the
presented arguments and lines of evidence .  A more rigorous validity
test could be undertaken in a comprehensive investigation of dwarf
Kreutz sungrazers, detected with~corona\-graphs on board future
spacecraft, which could detect fainter objects than the SOHO's C2
and C3 coronagraphs.  Besides improved instrumentation needed to
collect sizable sets of fainter dwarf sungrazers, such a test will
require extensive orbital computations of the kind provided in the
past by Marsden.

\subsection{Prognostication,``Privilege''\,of Perihelion Survival, and
 Sungrazers C/1945 X1 and C/2024 S1} 
Both comets come with question marks, but the first one with a bigger
one.  Even though both objects~are~classified as bright dwarf sungrazers,
the first inevitably as a probable one on account of reports of no
detection after perihelion.  By contrast, the second~one~was~in~fact~seen
to perish before perihelion.  Furthermore, the orbit~of~the
first object, based on five observations made over a period of four
days, is known so poorly that it is not certain to which population
the comet belongs; probably~to Population~II, but Population~Ia could
not be ruled out completely.  The second comet is unquestionably a
member of Population~II, but its orbital period has not at all been
well determined.  For example, the updated orbit for C/2024~S1 by
the JPL's {\it Solar System Dynamics\/}~group\footnote{See
{\tt http:/$\!$/ssd.jpl.nasa.gov}} gives \mbox{900 $\!\pm\!$ 76 years}
for its original barycentric orbital period.  While
the findings from bright dwarf sungrazers do not contradict evidence
based on the fainter ones, as noted in Section~5, the population
and/or orbital uncertainties are bothersome as they make it extremely
difficult to follow the sungrazers' history.

Learning the history of sungrazers is critical for prognostication
purposes.  In my recent paper on the challenges of this work
(Sekanina 2026c) I mentioned the possibility of appearance of a
bright Kreutz sungrazer of Population~II in the coming years.
The prediction was based on a presumed similarity of behavior
at close proximity of perihelion
between the Great September Comet of 1882 (C/1882~R1) and its
immediate parent, the Chinese comet of 1138 --- entry
No.~403 in Ho's (1962) catalogue of ancient and medieval
observations of comets and novae in Chinese sources.

The similarity consists in that either of the two giant objects
appears to have split at perihelion rather extensively.  For
the 1882 sungrazer evidence is overwhelming (e.g., Kreutz 1888,
1891, Gill 1911) that up to six discrete nuclei were seen in an
oval sheath that enveloped them, and four of them were observed
well enough that Kreutz was able to determine their quality
orbits.  As for the 1138 comet, we know from Marsden's (1967)
computations that it fathered two sungrazers, C/1882~R1 and
Ikeya-Seki (C/1965~S1).  In addition, comet X/1702~D1 was
according to Kreutz (1901) moving in the orbit of the 1882
sungrazer and is another strong candidate for a fragment of
the 1138 comet.  And, as if not enough, Comet C/1618~V1,
recently reclassified as a Kreutz sungrazer by Meyer \&
Kronk (2026), also fits as a possible fragment of the 1138
comet, even though its orbital period would equal only
480~years, which could not be verified by observations.

As the most massive fragments of a tidally split comet appear
to have a tendency to be located near the middle of the chain,
as particularly well demonstrated by comet Shoemaker-Levy
(D/1993~F2) following its fragmentation into some two dozen
pieces at the time of close encounter wih Jupiter (e.g.,
Weaver et al.\ 1994), fragments of the 1138 comet should
continue to be returning to perihelion over a period of at
least $\sim$500~years centered more or less on 1882, if the
1618 sungrazer was one such fragment.  One could accordingly
expect that fragments would continue to arrive until perhaps
2130 or so, and one of them has been predicted to appear
shortly before or around 2030 (Sekanina 2026c).  One does
not need to emphasize that the art of prognostication is
a risky business by itself, but what makes it particularly
treacherous is the hidden chance of gradual nontidal
fragmentation of an initially sizable sungrazer along its
orbit --- precisely what this paper is all about.  One
expects a fairly bright object and gets crumbling rubble instead.

In the light of these considerations, I suspect~that~the
disappointment of 2024 --- six decades after the appearance
of comet Ikeya-Seki --- may in fact have been a botched
arrival of an initially sizable fragment of the 1138 comet
that fell apart on the way.  Under conditions of brutal
cascading fragmentation, one could not rule out any of
three equally likely scenarios, as follows:\\[-0.2cm]

(1) The wrecked sungrazer C/2024 S1 was all that survived from the
sibling of Ikeya-Seki.  A time estimate~of its previous perihelion
fits the comet of 1138 to~0.18$\sigma$.\\[-0.26cm]

(2) C/2024 S1 will be followed in the coming years by one or
more objects of similar appearance.\\[-0.26cm]

(3) C/2024 S1 was a precursor to a much brighter~frag\-ment
to arrive in the coming years.\\[-0.2cm]

In this context it is appropriate to speculate whether comet
C/1945~X1, which arrived 20~years before Ikeya-Seki, was in
fact its fragment that separated at a heliocentric
distance of about 140~AU or so after aphelion.
Unfortunately, we will never know.

Also appropriate is to remark that near the middle of the
nuclear train of comet D/1993~F2, right next to the major
fragments H, K, and L, two minor fragments, J and M, were
located, which disappeared soon after the comet's discovery,
never to be seen again.~Major and minor fragments could
be intermingled indiscriminately in the nuclear chain of
a tidally split comet.

The sequence of three Kreutz sungrazers discovered over the
past 15~years from the ground --- comet Lovejoy of 2011,
comet ATLAS of 2024, and comet MAPS of 2026 --- might or
might not be viewed as members of the 21st century cluster,
depending on the definition.  If naked-eye visibility
is mandatory, they obviously do not make up a cluster.
If the only condition is the (naked-eye or telescopic)
detection from the earth (rather~than~near the Sun from
aboard some spacecraft), then they do form a cluster.
Activity of the Kreutz system could of course add new
members in the coming years and decades.

Nonetheless, taking account of Marsden's (1967)~com\-pelling
conclusion that the clusters of Kreutz sungrazers must
be largely fortuitous, one is inclined to dismiss
the problem of clusters as a nonissue.  On the other hand,
the tight swarms of dwarf Kreutz sungrazers are definitely
genuine and of great importance in the evolution of
the system, in sharp contrast to the clusters.

This brings back the main topic of this paper --- the
perception of a gradual decline in the performance of
Kreutz sungrazers over the past half-century, manifested
by a marked deficit of naked-eye objects with brilliant
tails after perihelion, and a related topic of a shortfall
of Population~II sungrazers.  Perihelion survival begins
to look like the privilege of a select group of gigantic
sungrazers in the past that are no more.\pagebreak

\section{Summary and Conclusions} 
\nopagebreak
Efforts have been made in this work to document overwhelming
evidence for a monumental scale of the non\-tidal
fragmentation process, which, ignored before 2000, does
eventually affect all members of the Kreutz system one way
or another.  This process is of course irreversible and
a growing deficit of naked-eye sungrazers appears to be
its most striking outcome.

Other effects of cascading nontidal fragmentation are readily
perceived over the time since the appearance of the giant sungrazers
of the 19th century, and this will continue until the 26th or 27th
century, when the two are due back at perihelion.  A ranking-based
assessment shows a trend of this kind between the 19th and 21st
centuries, although the latter is disadvantaged.  This situation
may look like the Kreutz system is about to go downhill over the
forthcoming centuries, but no {\it ultimate\/} decline is being
predicted for at least one, and possibly two or more 750-year
cycles around the Sun.

Given the high propensity of Population II for cascading
fragmentation, it is counterintuitive that dwarf sungrazers
of Population~II are sparce compared to their likes of
Population~I.  Arguments are offered to propose that this
is so because their higher propensity for fragmentation
means that dwarf comets of Population~II are smaller 
and fainter than the detection threshold of current
spaceborne instrumentation.~Imaged with future improved
%
%
detectors, a formation of these objects may appear as
a continuous band of luminous material~spread along the
orbit, akin to a meteoroid stream or dust trail.\vspace{0.07cm}
\begin{center}
{\footnotesize REFERENCES}
\end{center}
\vspace{0.05cm}
\parbox{8.63cm}{\footnotesize
Battams, K., \& Knight, M.\ M.\ 2017, Phil.\ Trans.\ Roy.\ Soc.\ A, 375,
 \hspace*{0.3cm}20160257 \\[0.025cm]
Denneau, L.\ 2024, Cent.\ Bur.\ Electr.\ Tel., 5453 \\[0.025cm]
Gill, D.\ 1911, Ann.\ Cape Obs., 2, Pt.\ 1, 3 \\[0.025cm]
Hasegawa, I., \& Nakano, S.\ 2001, Publ.\,Astron.\,Soc.\,Japan,
 53,~931 \\[0.025cm]
Ho, P.-Y.\ 1962, Vistas Astron., 5, 127 \\[0.025cm]
Jewitt, D.\ C., Lu, J., \& Li, J.\ 2025, Astron.\ J., 169, 105 \\[0.025cm]
Knight,\,M.\,M., A'Hearn,\,M.\,F., Biesecker,\,D.\ A., et al.\,2010, Astron.
 \hspace*{0.3cm}J., 139, 926 \\[0.025cm]
Kreutz, H.\ 1888, Publ.\ Sternw.\ Kiel, No.\ 3 \\[0.025cm]
Kreutz, H.\ 1891, Publ.\ Sternw.\ Kiel, No.\ 6 \\[0.025cm]
Kreutz, H.\ 1901, Astron.\ Abhandl., 1, 1 \\[0.025cm]
Lovejoy, T.\ 2011, Cent.\ Bur.\ Electr.\ Tel., 2930 \\[0.025cm]
Marsden, B.\ G.\ 1967, Astron.\ J., 72, 1170 \\[0.025cm]
Marsden, B.\ G., \& Williams, G.\ V.\ 2008, Catalogue of Cometary
 \hspace*{0.3cm}Orbits 2008 (17th ed.). Cambridge, MA:\ IAU\vspace{-0.02cm}
 Central Bureau~for
 \hspace*{0.3cm}Astronomical Telegrams and Minor Planet Center, 195pp \\[0.025cm]
Maury, A.\ 2026, Cent.\ Bur.\ Electr.\ Tel., 5658 \\[0.025cm]
Meyer, M., \& Kronk, G.\ W.\ 2026, J.\ Astron.\ Hist.\ Herit., 29, 93 \\[0.025cm]
Paradowski, M.\ L.\ 2024, {\tt https:/$\!$/cobs.si/analysis} \\[0.025cm]
Sekanina, Z.\ 2000, Astrophys.\ J., 542, L147 \\[0.025cm]
Sekanina, Z.\ 2022, eprint arXiv:2212.11919 \\[0.025cm]
Sekanina, Z.\ 2023, eprint arXiv:2305.97682 \\[0.025cm]
Sekanina, Z.\ 2024a, eprint arXiv:2401.00845 \\[0.025cm]
Sekanina, Z.\ 2024b, eprint arXiv:2411.12941 \\[0.025cm]
Sekanina, Z.\ 2026a, eprint arXiv:2602.17626 \\[0.025cm]
Sekanina, Z.\ 2026b, Cent.\ Bur.\ Electr.\ Tel., 5681 \\[0.025cm]
Sekanina, Z.\ 2026c, eprint arXiv:2605.09938 \\[0.025cm]
Sekanina, Z., \& Chodas, P.\ W.\ 2007, Astrophys.\ J., 663, 657 \\[0.025cm]
Sekanina, Z., \& Chodas, P.\ W.\ 2012, Astrophys.\ J., 757, 127 \\[0.025cm]
Sekanina, Z., \& Kracht, R.\ 2015, Astrophys.\ J., 801, 135 \\[0.025cm]
Sekanina, Z., \& Kracht, R.\ 2022, eprint arXiv:2206.10827 \\[0.025cm]
Sekanina, Z., \& Kr\'olikowska, M.\ 2026, eprint arXiv:2607.25939 \\[0.025cm]
Weaver, H.\ A., Feldman, P.\ D., A'Hearn, M.\ F., et al.\ 1994, Science,
 {\hspace*{0.3cm}}263, 787}
\vspace*{0.47cm} 
\end{document}